\documentclass{midl} 

\usepackage{booktabs}
\usepackage{xcolor}
\usepackage{soul}

\usepackage{mwe} 
\jmlrvolume{-- Under Review}
\jmlryear{2027}
\jmlrworkshop{Full Paper -- MIDL 2027 submission}
\editors{Under Review for MIDL 2027}

\title[Synthetic Quantitative MRI]{Synthetic quantitative MRI using a generative adversarial network with multi-contrast fusion}

\midlauthor{
\Name{Adam M. Saunders\nametag{$^{1}$}} 
\orcid{0000-0003-2912-9759} \Email{adam.m.saunders@vanderbilt.edu}\\
\addr $^{1}$ Vanderbilt University, Nashville, TN, USA \\
\Name{Aravind R. Krishnan\nametag{$^{1}$}} \Email{aravind.krishnan@vanderbilt.edu}\\
\Name{Gaurav Rudravaram\nametag{$^{1}$}} \Email{gaurav.rudravaram@vanderbilt.edu}\\
\Name{Nicholas Wolf\nametag{$^{1}$}} \Email{nicholas.wolf@vanderbilt.edu}\\
\Name{Lianrui Zuo\nametag{$^{1}$}} \Email{lianrui.zuo@vanderbilt.edu}\\
\Name{Tonia S. Rex\nametag{$^{1,2}$}} \Email{tonia.rex@vumc.org}\\
\addr $^{2}$ Vanderbilt University Medical Center, Nashville, TN, USA \\
\Name{Bennett A. Landman\nametag{$^{1,2}$}} \Email{bennett.landman@vanderbilt.edu}\\
}

\begin{document}

\maketitle

\begin{abstract}
Quantitative magnetic resonance imaging uses invertible models to provide quantifiable measurements for relaxometry parameters that change in aging and in pathologies such as traumatic brain injury. 
However, quantitative approaches typically require specialized acquisitions that are not typically available from retrospective datasets. 
Unpaired image translation models allow for the estimation of quantitative MRI from structural MRI.
Here, we propose a generative adversarial network inspired by CycleGAN that incorporates an attention mechanism to fuse features from all available structural MRI within a session, as well as a contrast embedding learned from the image to avoid conditioning on explicit acquisition parameters.
We train on sampled subjects from 16 studies from the Federal Interagency Traumatic Brain Injury Repository ($n=193$) and align to a reference quantitative MRI dataset ($n=138$). 
On a held-out test study ($n=21$), our model is significantly more accurate at estimating parameters $T_1$ and $T_2^*$  without requiring sequence parameters (average RMSE of 0.38 s for $T_1$ and 0.03 s for $T_2^*$, $p < 0.05$ using Wilcoxon signed rank test) than a published model by van Lune et al. after harmonization, and similar in performance to a baseline model with explicit acquisition parameters.
Our model is available at \url{https://github.com/MASILab/SQUAC}.
\end{abstract}


\section{Introduction}

Magnetic resonance imaging (MRI) is a versatile imaging modality that can be used to generate a wide variety of contrasts.
However, the signal intensity is not standardized across scanners or acquisition types, and site effects are common that can confound downstream analyses \cite{yangHarmonizationMagneticResonance2026}.
The contrasts produced by MRI are determined by the acquisition parameters of the pulse sequence used to generate a scan, as well as the underlying physical properties of the tissue.
The physical tissue properties include the longitudinal relaxation time $T_1$, the transverse relaxation time $T_2$ and the observed time $T_2^*$, and the proton density $PD$.
These properties can be estimated using quantitative MRI, which attempts to model the acquired MR signal and then invert this model using specialized acquisitions \cite{weiskopfQuantitativeMagneticResonance2021a}.
For example, magnetization-prepared 2 rapid acquired gradient echo (MP2RAGE) acquires two inversion recovery images to estimate $T_1$ maps \cite{marquesMP2RAGESelfBiasfield2010}, and multi-echo gradient echo (GRE) acquisitions can be used to estimate $T_2^*$ maps \cite{dupreTEdependentAnalysisMultiecho2021}.
However, the need for specialized acquisitions limits the availability of quantitative MRI.

\begin{figure}[tbp]
\floatconts
  {fig:problem}
  {\caption{Quantitative MRI acquisitions like MP2RAGE and multi-echo GRE require specialized pulse sequences with known invertible equations to estimate tissue parameters. Widely available structural MRI acquisitions provide insufficient information to solve the signal equations, so direct quantitative estimation is not possible.}}
  {\includegraphics[width=1\linewidth]{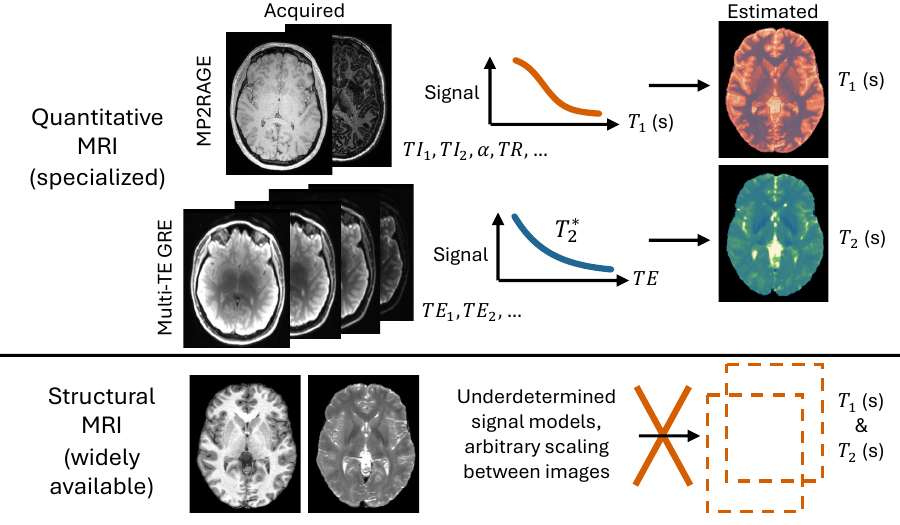}}
\end{figure}

Quantitative parameter mapping from conventional MRI acquisitions is an ill-posed problem \cite{weiskopfQuantitativeMagneticResonance2021a}.
Commonly-acquired structural MRI contrasts, including T1-weighted, T2-weighted, and fluid-attenuated inversion recovery (FLAIR) images still provide useful information about tissue properties, even if they do not provide directly invertible models for quantitative MRI.
For example, harmonization with attention-based contrast and artifact awareness (HACA3) uses an attention mechanism to combine images along with contrastive learning to disentangle anatomy, artifact, and contrast encodings \cite{zuoHACA3UnifiedApproach2023}.
Other works have explored the possibility of synthesizing quantitative MRI parameter maps from conventional MRI in the absence of specialized acquisitions.
\citet{jogMRImageSynthesis2015a} estimated acquisition parameters from images and used an atlas of quantitative MRI parameters to synthesize new contrasts.
\citet{vanluneQuantitativeMappingConventional2027} and \citet{qiuPhysicsguidedSelfsupervisedLearning2024a} used self-supervised deep learning models to estimate $T_1$, $T_2$, and $PD$ maps from structural MRI along with physics-informed MRI synthesis equations to reconstruct the original images.
Both models required constraints on the generated maps since many different combinations of $T_1$, $T_2$, and $PD$ can produce the same signal intensity for a given acquisition.
These models were trained on consistent acquisition types with varying acquisition parameters across different scanners and sites.
Synthetic multi-TI contrasts (SyMTIC) first uses HACA3 to harmonize images to a standardized set of acquisitions that can then be used to estimate $T_1$ and $PD$ maps \cite{haysSyntheticMultiinversionTime2026}.
Physics-driven parameter embedded network (PDPE-Net) also synthesizes quantitative MRI, training on synthetic T1-weighted, T2-weighted, and FLAIR contrasts generated from acquired $T_1$, $T_2$, and $PD$ maps using an MR physics model \cite{chenPhysicsdrivenNeuralNetwork2026}.

Both traditional quantitative MRI and recent deep learning approaches that incorporates physics-informed MRI synthesis equations rely on access to pulse sequence parameters from the acquisition.
However, having access to this metadata is not always possible, especially in retrospective datasets that have undergone anonymization or conversion from various scanner formats.
Furthermore, image synthesis equations are approximations of the underlying physics and may ignore the complexities of the image reconstruction, such as $k$-space compressed sensing or parallel imaging.
Instead of relying on a defined physics model, we suggest learning a representation of the acquisition process directly from the image and aligning to a reference dataset using unpaired image translation.

Learning to synthesize quantitative MRI from structural MRI across multiple contrasts can be seen as an image synthesis problem since the same physical parameters can be measured across different acquisitions \cite{yangHarmonizationMagneticResonance2026}.
However, with the exception of SyMTIC, these methods have only been validated with consistent acquisition types.
Large-scale meta-datasets of MRI like the Federal Interagency Traumatic Brain Injury Research (FITBIR) database \cite{thompsonCommonDataElements2015} contain a wide variety of acquisition types and parameters, with varying contrast and metadata availability.
In this work, we propose a synthetic quantitative imaging with acquisition conditioning (SQUAC) to synthesize quantitative MRI from structural MRI with no specific acquisitions required and no explicit pulse sequence parameters required for training or inference.

\begin{figure}[tbp]
\floatconts
  {fig:idea}
  {\caption{We introduce a CycleGAN conditioned on an acquisition encoding and a parameter encoding with a multi-contrast fusion using an attention mechanism. We align the estimated quantitative MRI maps to a reference dataset. Generator G maps from structural MRI to quantitative MRI parameters, while generator F learns the inverse transform.}}
  {\includegraphics[width=1\linewidth]{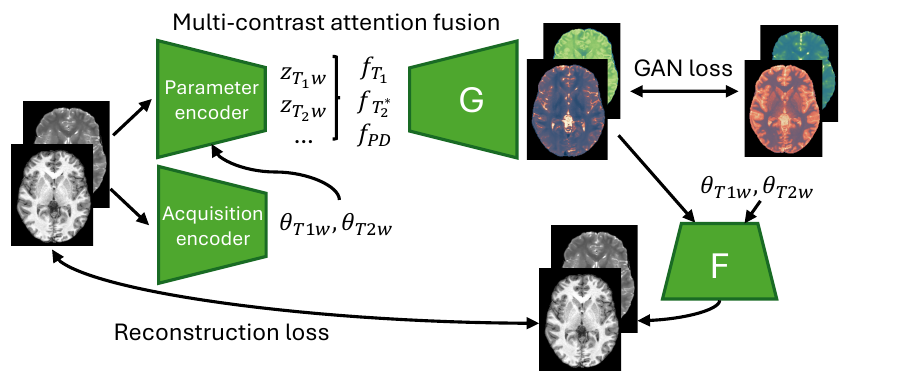}}
\end{figure}

We propose using a CycleGAN architecture to perform unpaired image translation from structural MRI to quantitative MRI.
Inspired by HACA3 \citep{zuoHACA3UnifiedApproach2023} and \citet{vanluneQuantitativeMappingConventional2027}, we incorporate multi-contrast fusion using an attention mechanism to learn from any available set of structural MRI contrasts.
We contribute a model that learns a representation of acquisition parameters from each contrast, bypassing the need for explicit pulse sequence parameters for training as in \citet{vanluneQuantitativeMappingConventional2027}.
This allows us to learn from large-scale meta-datasets with sparse and incomplete pulse sequence information.

\section{Methods}

\subsection{Data and Preprocessing}
\label{sec:data_preprocessing}

We used unpaired structural MRI and quantitative MRI for training.
The structural MRI dataset consisted of T1-weighted, T2-weighted, and FLAIR images from 16 studies from the Federal Interagency Traumatic Brain Injury Research database (FITBIR) \cite{thompsonCommonDataElements2015}. 
We sampled 193 subjects from an organized and quality-controlled subset of the FITBIR database \cite{saundersQualityAssuranceFederal2026} based on the availability of acquisition parameters in the metadata.
In total, there were 188 T1-weighted images, 156 T2-weighted images, and 185 FLAIR images across varying acquisition types and parameters.
We selected these images based on the availability of acquisition parameters in the metadata for fair comparison across all methods.

Since large scale datasets like FITBIR usually do not typically contain quantitative MRI but have abundant structural MRI, we used the images to learn a rich representation of structural MRI and validated on both simulated and in vivo data.
The quantitative MRI datasets consisted of openly-available datasets.
For training, we used a reference multi parameter mapping (MPM) quantitative MRI dataset consisting of $T_1$, $T_2^*$, and $PD$ maps from 138 adults across the lifespan \cite{callaghanWidespreadAgerelatedDifferences2014}.
First, we validated using simulated MRI using a BrainWeb phantom \cite{collinsDesignConstructionRealistic1998}. We calculated the average $T_1$, $T_2^*$, and $PD$ values and select $T_2 = 0.2$ s for each tissue type in the the MPM dataset and used these values to generate simulated T1-weighted, T2-weighted, and FLAIR images using MRzero \cite{endresPhaseDistributionGraphs2024}. Second, we validated using the myelin imaging reliability and reproducibility resource (MIRROR) dataset, which includes T1-weighted and T2-weighted images from 21 participants \cite{meislerOpenTestRetest2026}.
The MIRROR dataset includes quantitative $T_1$ maps from MP2RAGE and quantitative $T_2^*$ maps from multi-echo gradient echo acquisitions from the same subjects \cite{dupreTEdependentAnalysisMultiecho2021}.

We followed the preprocessing described in \citet{saundersPhenotypeDiscoveryTraumatic2026}.
We first super-resolved all structural images with through-plane voxel spacing more than three times the in-plane voxel spacing using SMORE \cite{zhaoSMORESelfSupervisedAntiAliasing2021}.
Then, we use N4 bias field correction \cite{tustisonN4ITKImprovedN32010} to correct for intensity inhomogeneities.
Finally, we used ANTs to rigidly register all images within a session to the T1-weighted image if available \cite{avantsReproducibleEvaluationANTs2011}.
We registered all images to the MNI152 template so everything is in a common spatial framework for training \cite{fonovUnbiasedNonlinearAverage2009}.
We also used UNesT to segment the T1-weighted images \cite{yuUNesTLocalSpatial2023}.
For comparison across tissue types, we used a hierarchical clustering of labels from UNesT to classify the tissues into subcortical gray matter (GM), cortical gray matter (CGM), brainstem, cerebellum, and cerebral white matter (WM) \cite{asmanStatisticalLabelFusion2014}.

\subsection{CycleGAN with attention-based contrast fusion}

Our goal is to generate synthetic quantitative MRI maps for parameters $(y_{T_1}, y_{T_2^*}, y_{PD}) \in Y$ from conventional structural MRI acquisitions $(x_{T_1w}, x_{T_2w}, x_{FLAIR}) \in X$.
The architecture for SQUAC is based on a CycleGAN \cite{zhuUnpairedImagetoImageTranslation2017}. 
A CycleGAN consists of two generators and two discriminators that learn to map between two domains.
Here, the first generator $G: X \to Y$ maps structural MRI to quantitative MRI, while discriminator $D_Y$ learns to distinguish between real and synthetic quantitative MRI maps. 
The second generator $F: Y \to X$ maps quantitative MRI back to structural MRI, while discriminator $D_X$ learns to distinguish between real and synthetic structural MRI.

The generator $G$ should synthesize quantitative maps from any subset of available structural MRI contrasts. 
Inspired by HACA3 \cite{zuoHACA3UnifiedApproach2023}, we use an attention mechanism to fuse features from all available contrasts, thus producing a parameter encoding from which we can estimate the quantitative maps.
For each available contrast $c \in \mathcal{A}$, we extract features $z_c$ from the input image $x_c$.
The generator is a UNet \cite{ronnebergerUNetConvolutionalNetworks2015}.
The features $z_c$ are extracted from the bottleneck layer of the UNet along with all intermediate skip-connection features from the encoder.
We then project keys $k_c$ and values $v_c$ from the features $z_c$.
The queries $q_p$ are fixed embeddings learned for each parameter $p \in \{T_1, T_2^*, PD\}$. 
They are fixed for all subjects and do not depend on the input images. The fused features $f_p$ are then passed through the decoder of the UNet to generate each of the predicted quantitative parameter maps.

\subsection{Learned acquisition conditioning without explicit parameters}

The generators $G$ and $F$ are conditioned on the acquisition of the input images in order to learn a mapping from structural MRI to quantitative MRI and vice versa.
One option is to explicitly condition the generators on the sequence parameters of the input images using something like FiLM \cite{perezFiLMVisualReasoning2018}.
We call this approach SQUAC-Explicit, where we condition the generators on acquisition parameters $\theta = (s, TR, TE, TI, \alpha, B_0)$, where $s$ is a one-hot encoding of the sequence type (GRE, spin echo, inversion recovery spin echo, MPRAGE), $TR$ is the repetition time, $TE$ is the echo time, $TI$ is the inversion time, $\alpha$ is the flip angle, and $B_0$ is the magnetic field strength.
These are the major acquisition parameters used in a MRI synthesis equation similar to \citet{vanluneQuantitativeMappingConventional2027}.
However, acquisition parameter metadata is often missing or incomplete in retrospective datasets.
Therefore, we also propose SQUAC-$\theta$, where we learn a contrast embedding $\theta_c \in \mathbb{R}^2$ for each contrast $c \in \mathcal{A}$ using an encoder network $E: X \to \Theta$.
This contrast embedding is learned directly from the image, not from the acquisition parameters.

For a subject with available contrasts $\mathcal{A}$, let $x_c$ denote a structural MRI of contrast $c$ acquired with parameters $\theta_c$. 
During training, we input a subset of available contrasts $\mathcal{S} \subset \mathcal{A}$ to the generator $G$ and withhold at least one contrast. Then, the generator predicts quantitative maps $\hat{y} = G(\{(x_c, \theta_c)\}_{c \in \mathcal{S}})$.
The overall loss function for the model includes adversarial losses for the generators $G$ and $F$ and discriminators $D_Y$ and $D_X$, cycle-consistency losses on reconstructed images and quantitative maps.

The discriminators $D_Y$ and $D_X$ are PatchGANs \cite{isolaImagetoImageTranslationConditional2017} with losses averaged over a grid of $70 \times 70$ patches, based on a buffer of the last 50 images generated by the generators.
We use a least-squares objective for adversarial losses \cite{maoLeastSquaresGenerative2017}.
For the quantitative maps, $\mathcal{L}_{\mathrm{adv}}(G, D_Y) = \mathbb{E}[(D_Y(\hat{y}) - 1)^2]$ and $\mathcal{L}_D(D_Y) = \tfrac{1}{2}\mathbb{E}[(D_Y(y) - 1)^2] + \tfrac{1}{2}\mathbb{E}[D_Y(\hat{y})^2]$.
The losses for synthesized structural MRI are defined similarly.
The cycle-consistency loss for the generator $G$ is $\mathcal{L}_{\mathrm{cyc}}(G, F) = \mathbb{E}_{c \in \mathcal{S}}\|F(\hat{y};\theta_c) - x_c\|_1 + \mathbb{E}_{c \notin \mathcal{S}}\|F(\hat{y};\theta_c) - x_c\|_1$.
In this loss, we include a cross-contrast reconstruction loss using withheld contrasts $c \notin \mathcal{S}$ to ensure that the quantitative maps can produce withheld contrasts.
The cycle-consistency loss for the generator $F$ is $\mathcal{L}_{\mathrm{cyc}}(F, G) = \mathbb{E}\|G(\hat{x};\theta_c) - y\|_1$.
For SQUAC-$\theta$, we also include a cycle-consistency loss on the learned acquisition parameters $\mathcal{L}_{\theta} = \mathbb{E}_{c}\|E(\hat{x}_c) - E(x_c)\|_1$ to ensure that the learned acquisition encoding from synthesized images match the learned acquisition encoding from the original images.
We set the loss weights to $\lambda_{\mathrm{adv}_G} = 0.1$, $\lambda_{\mathrm{adv}_F} = 0.1$, $\lambda_{\mathrm{cyc}_G} = 1$, $\lambda_{\mathrm{cyc}_F} = 1$.
For SQUAC-Explicit, $\mathcal{L}_{\theta}$ is not used, while for SQUAC-$\theta$, $\lambda_{\theta} = 0.1$.
The overall objective function for SQUAC-$\theta$ for the generators and $\theta$ encoder $E$ is
\begin{equation}
  \begin{split}
\mathcal{L}_{SQUAC-\theta} = & \lambda_{\mathrm{adv}_G} \mathcal{L}_{\mathrm{adv}}(G, D_Y) + \lambda_{\mathrm{adv}_F} \mathcal{L}_{\mathrm{adv}}(F, D_X) \\
  & + \lambda_{\mathrm{cyc}_G} \mathcal{L}_{\mathrm{cyc}}(G, F) + \lambda_{\mathrm{cyc}_F} \mathcal{L}_{\mathrm{cyc}}(F, G) + \lambda_{\theta} \mathcal{L}_{\theta},
  \end{split}
\end{equation}
while the discriminators $D_X$ and $D_Y$ minimize $\mathcal{L}_D(D_Y)$ and $\mathcal{L}_D(D_X)$, alternating updates with the generators.

\subsection{Experiments}

We trained the model using the data described in Sec. \ref{sec:data_preprocessing}, splitting the structural MRI data on the subject level into 80\% training data and 20\% validation data.
We trained for 20,000 batches with a batch size of 10, using the Adam optimizer \cite{kingmaAdamMethodStochastic2014} with a learning rate of $2e-4$ for the generator and the discriminator.
We validated the model every 1000 batches, stopping early if the total validation loss had not decreased in the last 10 validations.

To evaluate the model, we estimated $T_1$, $T_2^*$, and $PD$ maps for the held-out BrainWeb phantom and MIRROR dataset.
We compared the root mean square error (RMSE) between the predicted and ground truth quantitative maps for each parameter, as well as the coefficient of variation (CV).
We compared SQUAC-Explicit, SQUAC-$\theta$, and a baseline model from \citet{vanluneQuantitativeMappingConventional2027}.
van Lune's model uses a self-supervised CNN to estimate $T_1$, $T_2$, and $PD$ maps from any available set of specific types of structural MRI acquisitions (T1-weighted spoiled gradient echo, T2-weighted turbo spin echo, and FLAIR turbo spin echo).
Since these types of acquisitions are not available for the MIRROR dataset, we followed the method of \citet{haysSyntheticMultiinversionTime2026} to harmonize the available structural MRI to the required acquisitions using HACA3+ \cite{haysHarmonizingMRImages2026a} before applying van Lune's model.
van Lune's model does not distinguish between $T_2$ and $T_2^*$, so we treated the estimated transverse relaxation time as an estimate of $T_2^*$ for comparison.

\section{Results}

First, we ran all methods on the simulated BrainWeb phantom data (Fig. \ref{fig:qual_brainweb}). 
No method is able to completely recover the ground truth values for the quantitative maps, and errors are largest in the cortical GM. 
All of the methods present a slight bias in the parameter estimates. 
The error is lower using SQUAC-Explicit and SQUAC-$\theta$ compared to van Lune's model.

\begin{figure}[!tb]
\floatconts
  {fig:qual_brainweb}
  {\caption{On simulated BrainWeb phantom data, all methods mostly underestimate values for $T_1$, $T_2^*$, and $PD$. The errors are largest in the cortical GM. SQUAC-Explicit and SQUAC-$\theta$ both are slightly more accurate than using van Lune's model, though the errors across $T_2^*$ are similar.}}
  {\includegraphics[width=1\textwidth]{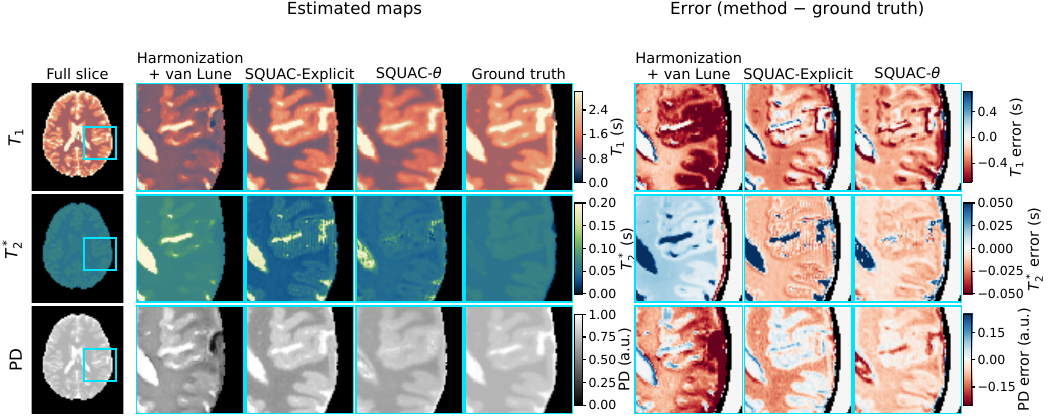}}
\end{figure}

Next, we visualized a sagittal slice from the estimated quantitative $T_1$ and $T_2^*$ maps (Fig. \ref{fig:qual}).
The MIRROR dataset does not provide $PD$ maps for comparison.
van Lune's model after harmonization shows lower estimated $T_1$ values, especially in the gray matter.
Over the whole brain, van Lune's model estimates higher $T_2^*$ values than the ground truth.
The model was trained excluding the top and bottom 5\% of slices, so the estimated maps are inaccurate in these slices.
We excluded these slices from all models for the quantitative evaluation.
The ground truth values of $T_2^*$ are relatively constant across the brain compared to $T_1$.

\begin{figure}[!tb]
\floatconts
  {fig:qual}
  {\caption{The quantitative MRI maps compared to ground truth data show similar results across datasets. Harmonization with van Lune's model estimates are less accurate and do not produce consistent results in the top and bottom 5\% of slices that were excluded from training. SQUAC-Explicit and SQUAC-$\theta$ produce visually similar results. Cortical GM boundaries (magenta) show that the largest differences are in the cortical GM due to partial volume effects from the CSF in the sulci, where parameter estimation is unstable.}}
  {\includegraphics[width=1\textwidth]{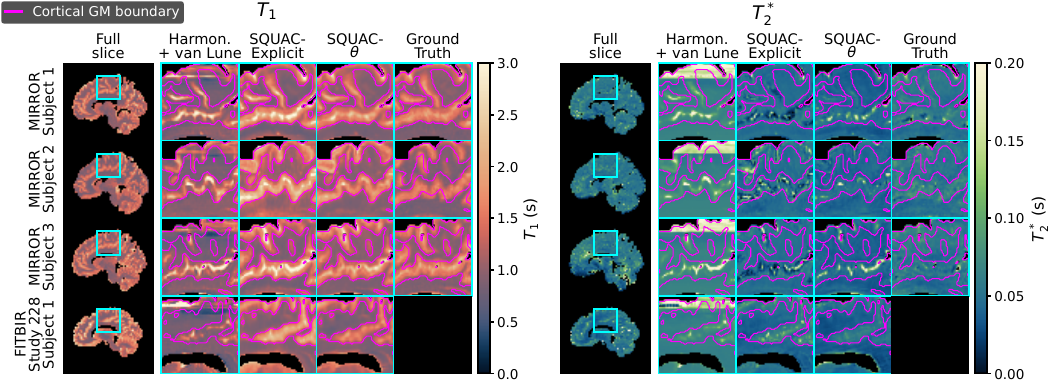}}
\end{figure}

SQUAC-Explicit and SQUAC-$\theta$ provide closer estimates to the ground truth quantitative maps.
The main differences in $T_1$ are in the cerebrospinal fluid (CSF) where the estimated $T_1$ values are higher than the ground truth.
Estimation of relaxometry parameters in CSF is difficult due to the motion of fluid and partial volume effects.
The $T_2^*$ maps actually show slightly more contrast than in the ground truth maps, potentially because it was estimated using structural acquisitions with higher gray matter-white matter contrast than the ME-GRE acquisition.
Averaging across regions of interest, a Bland-Altman style analysis comparing errors across the range of ground truth values show that there is a bias in cortical GM for $T_1$ (Fig. \ref{fig:quant}). 
This demonstrates that the errors in SQUAC-Explicit and SQUAC-$\theta$ are largely driven by a bias in cortical GM parameters.
The largest variability in both $T_1$ and $T_2^*$ is in the cortical GM as well.
The slight diagonal trend across $T_2^*$ values indicates that the examined methods are producing a wider range of values than the ground truth.
This trend is least pronounced in SQUAC-$\theta$.
Cerebral WM and subcortical GM have lower variability and bias in all methods for both parameters.

\begin{figure}[!tb]
\floatconts
  {fig:quant}
  {\caption{Bland-Altman style plots of the agreement between the estimated and ground truth quantitative MRI maps averaged across regions of interest show that errors are largely driven by a bias in cortical GM parameters in SQUAC-Explicit and SQUAC-$\theta$. This could be due to partial volume effects from CSF in the sulci. $T_2^*$ values have a high variability and slight bias in all methods.}}
  {\includegraphics[width=1\linewidth]{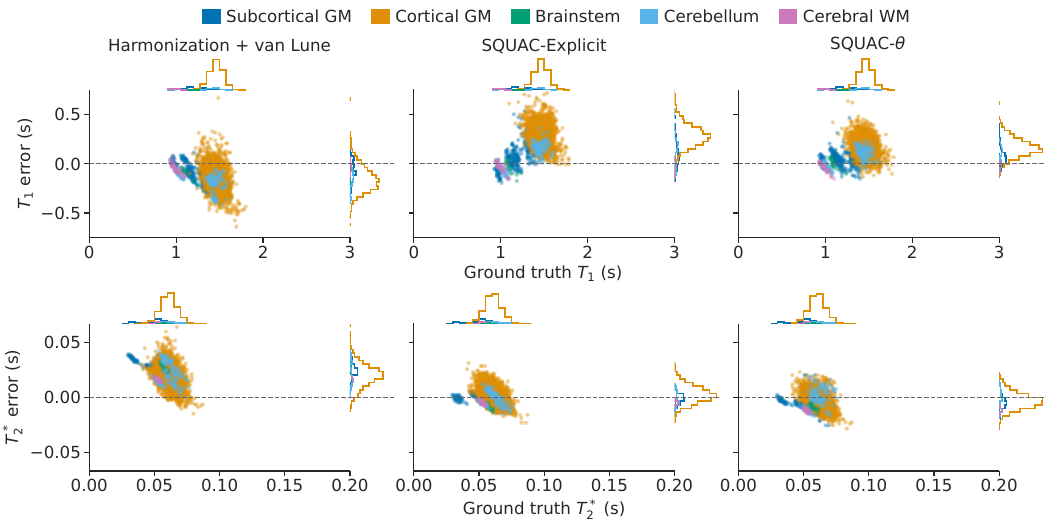}}
\end{figure}

The error is lower in SQUAC-Explicit and SQUAC-$\theta$ compared to harmonization with van Lune's model.
Using a Wilcoxon signed-rank test, SQUAC-Explicit and SQUAC-$\theta$ have significantly lower RMSE than harmonization with van Lune's model for both $T_1$ and $T_2^*$ across the whole brain ($p < 0.05$) (Table \ref{tab:results}).
While the results from SQUAC-Explicit and SQUAC-$\theta$ appear visually similar, the differences between parameters are significant. 
The CV across the whole brain for the ground truth is around 30\% for both $T_1$ and $T_2^*$.
All methods increase the CV, indicating a wider range of estimated values than the ground truth.
SQUAC-Explicit and SQUAC-$\theta$ both increase the CV substantially for $T_2^*$.

\begin{table}[!tb]
\centering
\caption{Estimated relaxometry parameter errors compared to ground truth and coefficients of variation across the brain.}
\label{tab:results}
\begin{tabular}{lcccc}
\toprule
 & \multicolumn{2}{c}{RMSE (s)} & \multicolumn{2}{c}{CV (\%)} \\
\cmidrule(lr){2-3} \cmidrule(lr){4-5}
Method & $T_1$ & $T_2^*$ & $T_1$ & $T_2^*$ \\
\midrule
Ground truth & -- & -- & 28.6 $\pm$ 1.7 & 33.0 $\pm$ 2.4 \\
\midrule
Harm. + van Lune & 0.454 $\pm$ 0.049 & 0.037 $\pm$ 0.001 & 37.4 $\pm$ 0.8 & \textbf{34.5 $\pm$ 1.0} \\
SQUAC-Explicit & 0.433 $\pm$ 0.071* & \textbf{0.028 $\pm$ 0.001}* & 37.1 $\pm$ 0.9 & 41.7 $\pm$ 1.1 \\
SQUAC-$\theta$ & \textbf{0.378 $\pm$ 0.073}* & 0.030 $\pm$ 0.001* & \textbf{34.6 $\pm$ 0.4} & 51.0 $\pm$ 1.9 \\
\bottomrule
\addlinespace[2pt]
\multicolumn{5}{l}{\footnotesize $^{*}p<0.05$ vs.\ Harmonization + van Lune (Wilcoxon signed-rank test).}
\end{tabular}
\end{table}

\section{Discussion and Conclusion}

Learning from a large set of acquisition parameters is useful for quantitative MRI estimation. 
However, because these parameters are not always available, SQUAC-$\theta$ learns to synthesize quantitative MRI without acquisition parameters.
SQUAC-$\theta$ performs similarly for $T_1$ estimation compared to SQUAC-Explicit and only slightly worse for $T_2^*$ estimation.
Both outperform harmonization followed by van Lune's model, which incorporates a physics-informed signal reconstruction model.
These results suggest that learning a contrast embedding is sufficient to condition the model on acquisition parameters, and explicit acquisition parameters are not necessary for synthesizing quantitative MRI.
While van Lune's model also does not explicitly condition on acquisition parameters, it incorporates data from three specific acquisition types, meaning at least minimal acquisition metadata is necessary for training and inference \cite{vanluneQuantitativeMappingConventional2027}.
Note that van Lune's model was originally trained and tested on a consistent set of acquisition types with no harmonization.
Because these types of acquisitions were not consistently available across the FITBIR datasets, we chose to use harmonization with HACA3+ to synthesize the required acquisitions before applying van Lune's model.
This approach was described and validated in \citet{haysSyntheticMultiinversionTime2026}, albeit for a different model that estimates $T_1$ and $PD$ maps.

We noticed a slight bias for all estimated parameters in the BrainWeb phantom. 
We aligned our data as much as possible to the reference values for $T_1$, $T_2^*$, and $PD$ from the MPM qMRI dataset to reduce bias.
There were also slight biases present when comparing to the MIRROR dataset, indicating that all methods did not completely recover accurate quantitative MRI values. 
Therefore, the values of the estimated quantitative maps should be interpreted with care when synthesizing quantitative MRI from structural MRI.

We could have also chosen to retrain van Lune's model on our data.
Their model uses physics-informed signal reconstruction using MRI synthesis equations.
However, these equations are approximate. 
For example, their method does not distinguish between $T_2$ and $T_2^*$, which are different physical parameters that can be estimated from different acquisitions.

We only evaluated the model on a single simulated BrainWeb phantom as well as the MIRROR dataset.
We chose to use the MIRROR dataset because it includes both $T_1$ and $T_2^*$ maps as well as conventional T1-weighted and T2-weighted structural MRI.
However, comparison of quantitative MRI across datasets is difficult due to differences in quantitative mapping methods.
For example, the reference dataset we used for training using multi-parameter mapping (MPM) to estimate $T_1$, $T_2^*$, and $PD$ maps \cite{callaghanWidespreadAgerelatedDifferences2014}, while the MIRROR dataset uses MP2RAGE to estimate $T_1$ maps and multi-echo gradient echo acquisitions to estimate $T_2^*$ maps \cite{dupreTEdependentAnalysisMultiecho2021}.
These methods use different signal models and can produce different estimates, though they can be calibrated to match using limited data \cite{saundersComparisonCalibrationMP2RAGE2025}.

While we chose to focus on this model as a method for synthesizing quantitative MRI, it could also be used as a harmonization model.
The learned contrast encoding could be used as a target contrast for harmonization, allowing harmonization through a quantitative physics-informed latent representation instead of a compressed latent space as in HACA3 \cite{zuoHACA3UnifiedApproach2023}.

In this work, we proposed SQUAC, a method for estimating quantitative MRI from conventional structural MRI without requiring specific acquisitions or sequence parameters.
Code for training on new data as well as for running inference using the pretrained weights is available online in open source at \url{https://github.com/MASILab/SQUAC}, allowing synthesis of quantitative MRI from user-supplied structural MRI.

\clearpage  
\midlacknowledgments{
  \begingroup
  \setlength{\emergencystretch}{3em}
  \sloppy
  This work was supported by DoD grant HT94252410563 and NIH K99CA307870.
  Data and/or research tools used in the preparation of
  this manuscript were obtained and analyzed from the
  controlled access datasets distributed from the DoD-
  and NIH-supported Federal Interagency Traumatic Brain
  Injury Research (FITBIR) Informatics Systems. FITBIR
  is a collaborative biomedical informatics system
  created by the Department of Defense and the National
  Institutes of Health to provide a national resource
  to support and accelerate research in TBI. Dataset
  identifiers:
  FITBIR-STUDY0000220, FITBIR-STUDY0000226,
  FITBIR-STUDY0000228, FITBIR-STUDY0000234,
  FITBIR-STUDY0000246, FITBIR-STUDY0000267,
  FITBIR-STUDY0000279, FITBIR-STUDY0000310,
  FITBIR-STUDY0000321, FITBIR-STUDY0000329,
  FITBIR-STUDY0000330, FITBIR-STUDY0000348,
  FITBIR-STUDY0000349, FITBIR-STUDY0000363,
  FITBIR-STUDY0000364, and FITBIR-STUDY0000409.
  This manuscript reflects the views of the authors
  and may not reflect the opinions or views of the
  DOD, NIH, or of the Submitters submitting original
  data to FITBIR Informatics System. We used generative
  AI to create, debug, edit, and autocomplete code.
  We take accountability for the review of all work
  generated by AI.
  \par
  \endgroup
}

\bibliography{midl-samplebibliography}

\appendix





\end{document}